\documentclass{article}
\newcommand{\projectpath}{}
\makeatletter
\edef\input@path{{\projectpath}}
\makeatother
\usepackage{iclr2027_conference,times}

\usepackage{amsmath,amsfonts,bm}

\def\eqref#1{equation~\ref{#1}}
\def\Eqref#1{Equation~\ref{#1}}

\def\1{\bm{1}}

\DeclareMathAlphabet{\mathsfit}{\encodingdefault}{\sfdefault}{m}{sl}
\SetMathAlphabet{\mathsfit}{bold}{\encodingdefault}{\sfdefault}{bx}{n}

\usepackage[utf8]{inputenc} 
\usepackage[T1]{fontenc}    
\usepackage[hidelinks]{hyperref}       
\usepackage{url}            
\usepackage{booktabs}       
\usepackage{amsfonts}       
\usepackage{nicefrac}       
\usepackage{microtype}      
\usepackage{xcolor}         
\usepackage{makecell}

\usepackage{wrapfig}
\usepackage{multirow}
\usepackage{amsmath,amssymb,amsfonts,mathtools}
\usepackage{graphicx}
\usepackage{enumitem}
\usepackage{tikz}
\usetikzlibrary{arrows.meta,positioning,fit,calc}

\title{StapleBridge: Finite-Support Intervention Control for Stapled Peptide Optimization}
\author{%
  \begin{minipage}{\textwidth}
    \centering
    \vspace{0.5em}
    \large\bfseries
    Jingjie Zhang$^{1}$ \quad
    Hanqun Cao$^{1}$ \quad
    Yu Wang$^{4}$ \quad
    Yinuo Zhang$^{3}$ \\[0.4em]
    Chunbin Gu$^{1}$ \quad
    Pheng Ann Heng$^{1}$ \quad
    Pranam Chatterjee$^{2,3,\dagger}$\\
    \vspace{1em}
    \normalfont\normalsize
    $^{1}$Department of Computer Science and Engineering,
    The Chinese University of Hong Kong\\[0.15em]
    $^{2}$Department of Computer and Information Science,
    University of Pennsylvania\\[0.15em]
    $^{3}$Department of Bioengineering,
    University of Pennsylvania\\[0.15em]
    $^{4}$School of Computer Science,
    Peking University\\
    \vspace{0.5em}
    \small
    $^{\dagger}$Corresponding author:
    \texttt{pranam@seas.upenn.edu}
  \end{minipage}
}

\iclrfinalcopy
\usepackage{geometry}

\usepackage{fancyhdr}

\AtBeginDocument{%
    \fancyhead{}
    \renewcommand{\headrulewidth}{0pt}
}

\begin{document}
\maketitle

\begin{abstract}
Hydrocarbon stapling covalently links two peptide side chains to constrain peptide conformation and can improve proteolytic stability and cellular uptake. Recent computational cyclic-peptide design has largely focused on \textit{de novo} generation, yet redesigning a functional peptide from scratch can perturb sequence and structural context important for its function. Constrained local editing requires a framework to select chemically and geometrically valid modifications despite scarce paired linear-to-stapled supervision. To address this, we introduce \textbf{StapleBridge}, a chemistry-aware discrete Schr\"odinger-control framework for optimizing existing peptides through hydrocarbon stapling. For each peptide, StapleBridge constructs a finite set of executable interventions and maps each to a canonical minimal-edit product, making the optimal intervention distribution exactly computable from terminal utility. Distilling this distribution into an amortized controller provides plan-level supervision without paired examples and enables efficient intervention selection on unseen peptides. On test leads supported by the fixed, property-independent intervention catalog, StapleBridge improves predicted permeability for 81.13\% of leads, with a mean permeability gain of 0.169 compared with 0.140 for the strongest matched plan-level baseline. Cross-predictor permeability evaluation and an orthogonal, post-selection 3D evaluation support our observed predicted gains and structural compatibility, while computational experiments on N-methylation and disulfide cyclization support extension to additional chemistries. Overall, StapleBridge enables property-guided refinement of existing peptide leads by learning which feasible chemical edits to apply without paired linear-to-stapled supervision. Code is available at \url{https://anonymous.4open.science/r/Staplebridge-A05A/}.\end{abstract}

\section{Introduction}
\label{sec:intro}

Cyclic peptides are attractive therapeutic scaffolds because conformational constraint can improve structural preorganization and proteolytic stability while retaining the molecular recognition capacity of peptides~\citep{zorzi2017cyclic,vinogradov2019macrocyclic}. Recent computational methods have made de novo cyclic-peptide design increasingly practical by incorporating geometric, cyclization-site, topological, and physicochemical constraints \citep{rettie2025cyclic,jiang2025zero,zhang2026geocycler,zhao2026apcyc,sun2026design}. These methods, however, primarily generate new molecules. When a functional peptide is already available, redesigning it from scratch may perturb sequence and structural context that contributes to its function, motivating approaches that introduce targeted chemical modifications while preserving the parent peptide.

Hydrocarbon stapling provides a localized and chemically interpretable way to modify an existing peptide while largely retaining its surrounding molecular scaffold \citep{schafmeister2000all,verdine2012stapled,walensky2014hydrocarbon}. Staple placement and sequence context affect cellular uptake and target engagement \citep{bird2016biophysical,chandramohan2024design,reyes2025structure}. Choosing an effective intervention therefore requires compatible staple chemistry, anchor spacing, and local geometry \citep{tan2016stapled}, while standardized paired data linking linear peptides to optimized stapled products remain scarce. Consequently, the desired stapled product is typically unknown during training, making direct supervised learning difficult. The key challenge is therefore to learn which feasible intervention to apply without direct supervision of the desired endpoint.

\begin{figure}[t]
    \centering
    \includegraphics[width=1\linewidth]{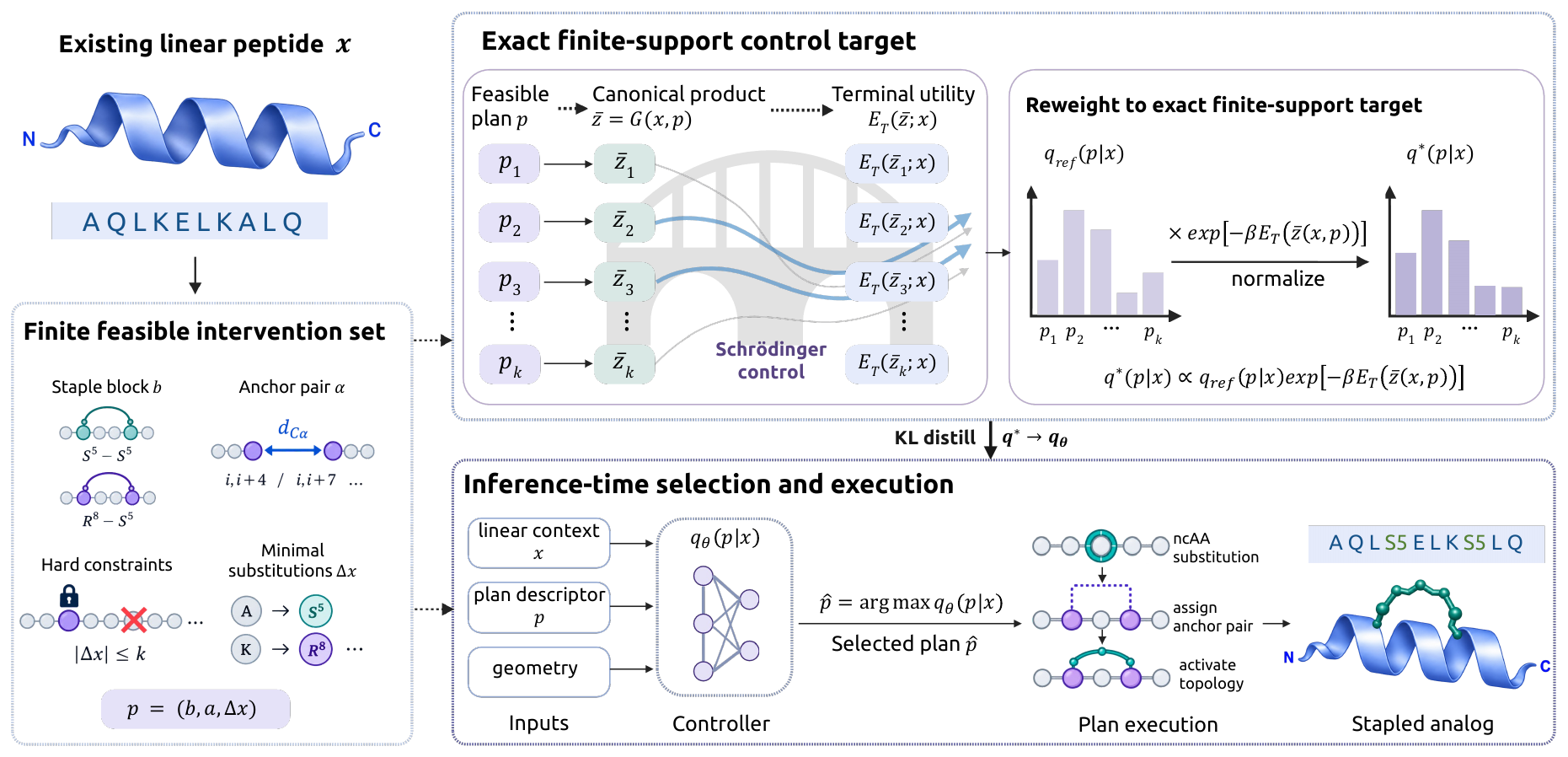}
    \caption{
    \textbf{Overview of StapleBridge.}
    Hydrocarbon stapling is represented by a finite, lead-specific space of chemically feasible interventions. The exact intervention distribution $q^\star(p\mid x)$ is computed during training and distilled into $q_\theta(p\mid x)$ for efficient plan selection and constraint-preserving execution on unseen peptide leads.
    }
    \label{fig:overview}
\end{figure}

KL-regularized stochastic control provides a distribution over candidate modifications by balancing terminal utility against deviation from a specified reference process \citep{todorov2006linearly,chen2021optimal,garg2024soft}.
In this work, we introduce \textbf{StapleBridge}, a discrete Schr\"odinger-control
framework for chemically constrained modification of existing peptides through
hydrocarbon stapling (Figure~\ref{fig:overview}). For each peptide, StapleBridge
constructs a finite set of feasible stapling interventions and maps each intervention
to a canonical minimal-edit product. This finite plan--product correspondence makes
the soft-optimal intervention distribution exactly computable under the specified
reference and terminal objective, which can then be distilled into a
peptide-conditioned controller for inference.  

On held-out leads, StapleBridge improves predicted permeability for 81.1\% of supported peptides. Post-hoc permeability and structural analyses further show higher native-contact retention and lower interface deviation, while extensions to N-methylation and disulfide cyclization support the portability of the formulation.
Our principal contributions are as follows.
\begin{enumerate}[itemsep=0pt,topsep=3pt]
    \item We define a finite, peptide-specific intervention-control problem
    for localized hydrocarbon stapling.

    \item We show that the canonical plan--product structure yields an exactly
    computable soft-terminal control target without requiring paired
    linear-to-stapled products.

    \item We distill the training-time terminal-property target into a context-aware controller, enabling intervention selection on unseen peptides without terminal-property queries at inference.
\end{enumerate}



\section{Related Work}
\label{sec:related}

\paragraph{Peptide and cyclic-peptide design.}
Recent generative models support controllable biological sequence and therapeutic peptide design
\citep{gruver2023protein,stark2024dirichlet,tang2025peptune}. Structure-aware and cyclic-peptide methods further incorporate sequence--structure compatibility,
cyclization geometry, topology, and physicochemical objectives \citep{kong2024full,li2024full,jiang2025zero,yang2026cpsea,zhang2026geocycler,wang2026muco,zhao2026apcyc,rettie2025cyclic,sun2026design}.
These approaches mainly address \textit{de novo} generation. Our setting modifies an existing functional peptide through a localized hydrocarbon-stapling intervention.

\paragraph{Hydrocarbon stapling.}
Hydrocarbon stapling constrains peptide conformation through side-chain crosslinks and can improve helicity, proteolytic stability, and cellular uptake, with effects depending strongly on staple placement and sequence context
\citep{schafmeister2000all,verdine2012stapled,walensky2014hydrocarbon,bird2016biophysical,tan2016stapled,reyes2025structure}.
Tools such as StaPep support structural analysis and permeability prediction of stapled peptides
\citep{wang2024stapep,chandramohan2024design},
but do not directly learn which feasible stapling intervention should be selected for a given peptide.

\paragraph{Schr\"odinger bridges and stochastic control.}
Schr\"odinger bridges and KL-regularized control define controlled dynamics relative to a reference process
\citep{schrodinger1932theorie,leonard2013survey,todorov2006linearly,chen2021optimal}.
Recent methods learn diffusion bridges through iterative fitting, score and flow matching, or optimal bridge matching
\citep{de2021diffusion,shi2023diffsbm,tong2023simulation,gushchin2024light}.
Extensions incorporate state costs, soft endpoint constraints, and reward-guided diffusion control
\citep{liu2024generalized,garg2024soft,han2025control}, while bridge distillation accelerates inference~\citep{gushchin2025inverse}.
Discrete formulations address graph transformation, categorical data, and peptide sequences
\citep{kim2025discrete,ksenofontov2025categorical,goel2026madsbm}.
BranchSBM learns branching dynamics with branch-specific growth, and EntangledSBM learns interacting particle dynamics
\citep{tang2025branchsbm,tang2025entangledsbm}.
StapleBridge operates on a finite, peptide-specific intervention space, where a canonical plan--product mapping makes the soft-terminal optimum directly computable and suitable for amortized distillation.

\section{Method}
\label{sec:method}

\subsection{Lead-specific feasible intervention space}

Let $x=(x_1,\ldots,x_L)$ denote an observed linear peptide lead of length $L$.
We restrict the search to chemically executable local interventions on $x$. A stapling intervention is $p=(b,a,\Delta x)$, where $b$ specifies the staple block, $a=(i,j)$ specifies the anchors,
and $\Delta x$ is the minimal set
of residue substitutions required to instantiate block $b$.
The experiments include two hydrocarbon stapling modes,
S5-S5 at $i,i{+}4$ and R8-S5 at $i,i{+}7$.

Each intervention uniquely determines a
\emph{canonical minimal-edit product},
\begin{equation}
\label{eq:canonical}
    \bar z(x,p)=G(x,p),
\end{equation}
obtained by applying exactly the substitutions in $\Delta x$,
assigning the prescribed anchors and block, and activating the stapled
topology.

We denote by $\mathcal K_{\mathrm{hard}}(x)$ the set of products satisfying
the chemistry, geometry, edit-budget, identity, and protected-position
constraints. The feasible intervention set is then
\begin{equation}
\label{eq:support}
    \mathcal H(x)
    =
    \left\{
        p:\bar z(x,p)\in\mathcal K_{\mathrm{hard}}(x)
    \right\}.
\end{equation}
A lead is hard-supported when this feasible intervention set is non-empty,
\begin{equation}
\label{eq:hard-support}
    h_{\mathrm{hard}}(x)
    =
    \mathbb{I}\!\left[\mathcal H(x)\neq\varnothing\right].
\end{equation}
Hard support depends on the predefined chemistry, geometry, and edit
constraints. Property predictors neither construct $\mathcal H(x)$ nor
determine $h_{\mathrm{hard}}(x)$, so the functional objective ranks
interventions that are already executable. Unsupported leads have no feasible
intervention under the fixed hydrocarbon design space. Exact constraint
definitions and numerical thresholds appear in
Appendix~\ref{app:implementation}.

Execution is represented after the intervention space has been fixed. A
peptide design state is $z=(s,a,b,m)$, where $s$ is the current monomer sequence, $a$ is an anchor pair, $b$ is the
committed staple block, and
$m\in\{\mathrm{linear},\mathrm{stapled}\}$ is the topology. The initial state
is $z_0(x)=(x,\varnothing,\varnothing,\mathrm{linear})$. A trajectory
$\tau=(z_0,\ldots,z_T)$ follows a discrete edit graph containing ncAA
substitution, anchor and block assignment, topology activation, and other
admissible local edits. It completes intervention $p$ when
$z_T=\bar z(x,p)$. This canonical contract keeps intervention selection,
terminal scoring, and execution tied to the same molecular state.

\subsection{Soft-terminal control on the feasible intervention space}

The reference distribution covers both the intervention and its execution.
Let $\widetilde R(\tau\mid x,p)$ denote the plan-aware reference edit
process, and let
\[
    \mathcal T(x,p)
    =
    \{\tau:z_0=z_0(x),\,z_T=\bar z(x,p)\}
\]
be the set of canonical-completing trajectories.
We define the completion-conditioned reference
\begin{equation}
\label{eq:conditional-reference}
    R^{\mathrm{can}}(\tau\mid x,p)
    =
    \widetilde R
    \bigl(
        \tau\mid x,p,\,
        Z_T=\bar z(x,p)
    \bigr),
    \qquad
    \tau\in\mathcal T(x,p).
\end{equation}
In practice, samples from this conditional law are obtained by drawing
from the plan-aware reference process and retaining exact canonical
completions.

The full reference path measure factorizes as
\begin{equation}
\label{eq:reference}
    R_x(p,\tau)
    =
    q_{\mathrm{ref}}(p\mid x)
    R^{\mathrm{can}}(\tau\mid x,p).
\end{equation}
The intervention-level reference incorporates empirical preferences over
hydrocarbon stapling modes while correcting for the number of available
anchor placements according to
\begin{equation}
\label{eq:qref}
    q_{\mathrm{ref}}(p\mid x)
    \propto
    \frac{
        \pi_{\mathrm{emp}}(\mu(p))^{\alpha}
    }{
        n_{\mu(p)}(x)
    },
    \qquad p\in\mathcal H(x),
\end{equation}
where $\mu(p)$ denotes the hydrocarbon-stapling mode and
$n_{\mu}(x)$ is the number of feasible interventions of mode $\mu$
for lead $x$. Here, $\pi_{\mathrm{emp}}$ is the empirical mode prior,
and $\alpha$ controls its strength.
The conditional edit reference assigns more probability to actions consistent
with the committed intervention and less probability to unnecessary off-plan
changes.
Details of the reference parameterization are provided in
Appendix~\ref{app:implementation}.

Lead optimization lacks a target endpoint distribution for each input peptide.
We therefore use the soft-terminal Schr\"odinger-control objective
\begin{equation}
\label{eq:sb-objective}
    P_x^\star
    =
    \arg\min_{P\ll R_x}
    \left\{
        \mathrm{KL}(P\Vert R_x)
        +
        \beta\,
        \mathbb E_P
        \left[
            E_T(Z_T;x)
        \right]
    \right\}.
\end{equation}
Here, $P\ll R_x$ restricts the candidate path law $P$ to the support of $R_x$,
and $\beta>0$ controls the terminal-energy penalty.
The KL term measures the information required to deviate from the
chemistry-aware reference process, while lower terminal energy corresponds to
more desirable stapled products.
Its optimal path law is the exponential tilt
\begin{equation}
\label{eq:path-tilt}
    P_x^\star(p,\tau)
    =
    \frac{
        R_x(p,\tau)
        \exp[-\beta E_T(Z_T;x)]
    }{
        \mathcal Z_x
    }.
\end{equation}

Here, $\mathcal Z_x$ normalizes the tilted path law.
The terminal energy is defined on the complete canonical product. Its general
form is
\begin{equation}
\label{eq:terminal-energy}
    E_T(\bar z;x)
    =
    \lambda_{\mathrm{prop}}E_{\mathrm{prop}}(\bar z)
    +
    \lambda_{\mathrm{edit}}d_{\mathrm{edit}}(\bar z,z_0)
    +
    \lambda_{\mathrm{geom}}\phi_{\mathrm{geom}}(\bar z)
    +
    \lambda_{\mathrm{block}}c(b).
\end{equation}
The $\lambda$ coefficients weight task-specific property energy, edit distance
$d_{\mathrm{edit}}$, geometric penalty $\phi_{\mathrm{geom}}$, and
staple-block cost $c(b)$. Here, $E_{\mathrm{prop}}(\bar z)$ denotes a
task-specific terminal property energy defined on the canonical product, with
lower values corresponding to more favorable terminal states. The concrete
property scorer, coefficients, and evaluation protocol used in the reported
experiments are described in Section~\ref{sec:experiments} and
Appendix~\ref{app:implementation}.

\subsection{Exact intervention distribution}

The canonical plan-product correspondence makes the key intervention
marginal of~\eqref{eq:sb-objective} exactly tractable.
For any
$\tau\in\mathcal T(x,p)$,
\[
    Z_T=\bar z(x,p),
\]
and hence the terminal energy is constant across all valid executions of
the same intervention,
\[
    E_T(Z_T;x)=E_T(\bar z(x,p);x).
\]
Marginalizing~\eqref{eq:path-tilt} over execution trajectories
therefore yields
\begin{equation}
\label{eq:qstar}
    q^\star(p\mid x)
    =
    \frac{
        q_{\mathrm{ref}}(p\mid x)
        \exp[-\beta E_T(\bar z(x,p);x)]
    }{
        \sum_{p'\in\mathcal H(x)}
        q_{\mathrm{ref}}(p'\mid x)
        \exp[-\beta E_T(\bar z(x,p');x)]
    }.
\end{equation}
Moreover, the complete optimal law factorizes as
\begin{equation}
\label{eq:optimal-factorization}
    P_x^\star(p,\tau)
    =
    q^\star(p\mid x)
    R^{\mathrm{can}}(\tau\mid x,p).
\end{equation}

\Eqref{eq:qstar} is the central computational consequence of
the formulation. The finite, lead-specific intervention space and deterministic plan–product mapping make \(q^\star(\cdot\mid x)\) exactly computable without paired linear-to-stapled training examples. This exact intervention distribution provides the plan-level supervision signal used for amortized intervention control.

\subsection{Amortized intervention control}

Direct evaluation of \(q^\star\) requires constructing and terminal-scoring every feasible canonical product. Amortization removes these exhaustive terminal-property queries at deployment.
We learn an amortized controller
\begin{equation}
\label{eq:qtheta}
    q_\theta(p\mid x)
    =
    \mathrm{softmax}_{p\in\mathcal H(x)}
    \left[
        \log q_{\mathrm{ref}}(p\mid x)
        +
        s_\theta(x,p)
    \right],
\end{equation}
where $s_\theta(x,p)$ combines sequence context, explicit intervention
descriptors, and plan-specific geometric information.
The exact target \(q^\star\) incorporates terminal-property evaluations during training. We distill this supervision into \(q_\theta\), so that test-time selection requires the lead and feasible-plan features, without querying the terminal-property predictor.
Training distills the exact intervention distribution by minimizing
\begin{equation}
\label{eq:plan-loss}
    \mathcal L_{\mathrm{plan}}
    =
    \mathrm{KL}
    \left(
        q^\star(\cdot\mid x)
        \Vert
        q_\theta(\cdot\mid x)
    \right).
\end{equation}

This converts a per-lead exact stochastic-control solution into an
amortized decision rule that generalizes to unseen peptide leads.
Architecture and representation details, including the pretrained
sequence encoder and geometric descriptors, are deferred to
Appendix~\ref{app:implementation}.

\subsection{Constraint-preserving execution and inference}

Intervention selection and execution are separated. A chemical modification is
selected from $q_\theta(p\mid x)$, after which a conditional transition policy
assigns the edit sequence that realizes it. The deployed process factorizes as
\begin{equation}
\label{eq:learned-factorization}
    P_{\Theta}(p,\tau\mid x)
    =
    q_\theta(p\mid x)
    P_\phi(\tau\mid x,p),
    \qquad
    \Theta=(\theta,\phi).
\end{equation}
The transition policy is fitted by terminal-energy-weighted maximum likelihood
on reference trajectories that reach the canonical product exactly. Detailed
weights and training losses appear in Appendix~\ref{app:implementation}.
Under the canonical contract, all successful executions of a fixed intervention
share the same terminal product and utility. The exact intervention distribution $q^\star$ provides the terminal-property
supervision, and the conditional policy learns valid realization of the selected plan. This
distinction follows directly from~\eqref{eq:optimal-factorization}.

At inference, $\mathcal H(x)$ is constructed using the chemistry and
geometry constraints. The distribution $q_\theta(p\mid x)$ is then evaluated
over the feasible interventions, and the selected plan is
\begin{equation}
    \hat p
    =
    \arg\max_{p\in\mathcal H(x)}
    q_\theta(p\mid x).
\end{equation}
The conditional policy then decodes a trajectory terminating at
$\bar z(x,\hat p)$.
The terminal property predictor used to construct the training target is
not queried to exhaustively rerank feasible interventions at test time.

\section{Experiments}
\label{sec:experiments}

\subsection{Experimental setup}
\label{sec:experimental_setup}
We used PepBench~\citep{kong2024full} for model development and evaluated on the LNR benchmark~\citep{tsaban2022harnessing}. A fixed preprocessing pipeline produced 4,020 training, 111 validation, and 77 test leads of at most 25 residues. These datasets contain peptide leads without paired linear-to-hydrocarbon-stapled products. Under the property-independent hard-support criterion in~\eqref{eq:hard-support}, 53 test leads admit at least one valid stapling plan. We evaluated support-conditioned metrics on this fixed subset and report support coverage over the full test set. Appendix~\ref{app:data} provides complete preprocessing details.

We compared StapleBridge against four constrained baselines under the same property-independent feasible intervention space $\mathcal{H}(x)$.
Under \textbf{Random Feasible}, plans are sampled uniformly from the strict feasible support.
Under \textbf{Empirical Reference}, interventions are drawn from $q_{\mathrm{ref}}(p\mid x)$ without learned terminal control.
\textbf{Generic-SB} is a matched flat action-space bridge with the same hydrocarbon-stapling task and surrogate objective but no explicit plan variable.
\textbf{Direct Plan Ranker (DPR)} is a strong plan-level baseline with the same feasible plans, lead context, geometric features, and intervention descriptors. Its training objective directly ranks terminal plans using their terminal scores.
The Original Linear peptide is used as the parent reference for lead-relative property changes.

For the hydrocarbon-stapling experiments, we instantiate the task-specific terminal utility with a frozen PeptiVerse~\citep{zhang2026peptiverse} property scorer. All methods use the same property-independent feasible support and frozen evaluation protocol. We report task-aligned property outcomes together with intervention-selection diagnostics; formal metric definitions are provided in Appendix~\ref{app:metrics}.
Alongside property-based outcomes, we report Plan Regret as a common-objective diagnostic of intervention selection. For each lead, the intervention selected by every method is evaluated under the same fixed plan-scoring criterion, and regret measures its gap to the best feasible intervention within $\mathcal{H}(x)$ under that criterion. Lower values indicate closer alignment with the common intervention objective. 

All orthogonal permeability and 3D analyses were performed post hoc on the same frozen products and did not affect training, checkpoint selection, or intervention ranking. The same fixed products were used throughout,
with complete protocols in Appendices~\ref{app:metrics}
and~\ref{app:structural_validation}.

\subsection{StapleBridge improves intervention selection}

Explicit plan-level modeling improved over the flat action-space baseline, as DPR reduced Plan Regret from 0.934 to 0.380 and increased mean $\Delta$Permeability from 0.123 to 0.140 (Table~\ref{tab:main_property}). StapleBridge further improved both metrics, reducing Plan Regret to 0.209 and increasing mean $\Delta$Permeability to 0.169, with 81.1\% of supported test peptides showing improved predicted permeability. With the intervention space and input features matched, StapleBridge's lower Plan Regret and larger permeability gain relative to DPR support the value of distribution-level supervision beyond direct scalar plan ranking.

\begin{table}[t]
\centering
\caption{
\textbf{Hydrocarbon-stapling intervention performance.}
All metrics are evaluated on the fixed 53-peptide subset of the 77-peptide test set that admits at least one valid stapling intervention. Property metrics use the frozen PeptiVerse surrogate. Random Feasible, Generic-SB, Direct Plan Ranker, and StapleBridge are reported as mean $\pm$ standard deviation over three independent runs; Empirical Reference is deterministic and reported once.
}
\label{tab:main_property}

\small
\setlength{\tabcolsep}{5.5pt}
\renewcommand{\arraystretch}{1.12}

\begin{tabular}{lccc}
\toprule
Method &
\shortstack{Permeability Improved $\uparrow$} &
\shortstack{$\Delta$Permeability $\uparrow$} &
\shortstack{Plan Regret $\downarrow$} \\
\midrule

Rand. Feasible
& $69.81\% \pm 3.27\%$
& $0.127 \pm 0.012$
& $0.891 \pm 0.160$ \\

Empirical Ref.
& $62.26\%$
& $0.062$
& $1.104$ \\

Generic-SB
& $68.55\% \pm 1.09\%$
& $0.123 \pm 0.001$
& $0.934 \pm 0.026$ \\

Direct Plan Ranker
& $73.58\% \pm 1.89\%$
& $0.140 \pm 0.006$
& $0.380 \pm 0.031$ \\

\textbf{StapleBridge}
& $\mathbf{81.13\% \pm 0.00\%}$
& $\mathbf{0.169 \pm 0.004}$
& $\mathbf{0.209 \pm 0.006}$ \\

\bottomrule
\end{tabular}
\end{table}

\subsection{Plan-level supervision improves objective alignment} 
Each component contributed differently to intervention selection, with all variants retaining the same feasible intervention space and hard constraints (Table~\ref{tab:ablation}). Removing the functional tilt reduced the permeability-improvement rate from 81.1\% to 69.2\% and mean $\Delta$Permeability from 0.169 to 0.120, consistent with its role in directing selection toward products with higher predicted permeability. Removing ESM2 local context produced a smaller degradation, reducing mean $\Delta$Permeability to 0.151 and increasing Plan Regret to 0.268. 

We further replaced the soft intervention target $q^\star$ with hard top-1 distillation. Hard top-1 supervision reduced mean $\Delta$Permeability from 0.169 to 0.160 and increased Plan Regret from 0.209 to 0.247. It also weakened recovery of the broader intervention ordering, reducing Spearman agreement with $q^\star$ from 0.661 to 0.548. These results indicate that the full soft target provides supervision over the relative quality of feasible interventions beyond the identity of the highest-ranked plan. 

Together, these ablations separate the roles of functional guidance, local sequence context, and distribution-level supervision in lead-specific intervention selection.

\begin{table}[t]
\centering
\caption{
\textbf{Ablation of intervention control.}
All variants share the same feasible intervention space, hard constraints, and controller architecture.
Hard Target Distillation replaces the soft target $q^\star$ with a one-hot top-1 target.
Top-1 Agreement and Spearman quantify recovery of $q^\star$.
Values are mean $\pm$ standard deviation over three runs.
}
\label{tab:ablation}

\small
\setlength{\tabcolsep}{5pt}
\renewcommand{\arraystretch}{1.12}
\resizebox{\linewidth}{!}{%
\begin{tabular}{lccccc}
\toprule
Variant &
\shortstack{Permeability\\Improved $\uparrow$} &
\shortstack{$\Delta$Permeability\\$\uparrow$} &
\shortstack{Top-1 Agree.\\w/ $q^\star$ $\uparrow$} &
\shortstack{Spearman\\w/ $q^\star$ $\uparrow$} &
\shortstack{Plan\\Regret $\downarrow$} \\
\midrule

w/o Functional Tilt
& $69.182 \pm 6.626$\%
& $0.120 \pm 0.014$
& $26.415 \pm 6.536$\%
& $0.022 \pm 0.154$
& $0.822 \pm 0.161$ \\

w/o ESM2 Local Context
& $79.874 \pm 1.089$\%
& $0.151 \pm 0.003$
& $49.686 \pm 1.089$\%
& $0.602 \pm 0.008$
& $0.268 \pm 0.012$ \\

Hard Target Distillation
& $80.503 \pm 1.089$\%
& $0.160 \pm 0.005$
& $50.943 \pm 1.887$\%
& $0.548 \pm 0.021$
& $0.247 \pm 0.015$ \\

\midrule
\textbf{StapleBridge (soft $q^\star$)}
& $\mathbf{81.132 \pm 0.000}$\%
& $\mathbf{0.169 \pm 0.004}$
& $\mathbf{51.572 \pm 1.089}$\%
& $\mathbf{0.661 \pm 0.006}$
& $\mathbf{0.209 \pm 0.006}$ \\

\bottomrule
\end{tabular}%
}
\end{table}

\subsection{Cross-predictor evaluation with CPMP}
We additionally evaluated the same frozen hydrocarbon-stapled products using the four assay-specific CPMP~\citep{jiang2025cyclic} predictors for PAMPA, Caco-2, RRCK, and MDCK. CPMP was applied after intervention selection and was not used for training, checkpoint selection, or plan ranking. StapleBridge achieved the strongest scores across the four endpoints (Table~\ref{tab:cpmp}), providing consistent cross-predictor support that its selected interventions remain favorable under a separately developed predictive model.

\begin{table}[t]
\centering
\caption{
\textbf{Cross-predictor evaluation with CPMP.}
Frozen products are evaluated using four assay-specific CPMP predictors.
Values are mean $\pm$ standard deviation over three predefined seeds.
Empirical Ref. is deterministic. Values are predicted \(\log_{10} P\) with permeability expressed in cm/s; higher (less negative) values indicate higher predicted permeability.
}
\label{tab:cpmp}

\small
\setlength{\tabcolsep}{5.5pt}
\renewcommand{\arraystretch}{1.12}

\begin{tabular}{@{}lcccc@{}}
\toprule
Method &
PAMPA $\uparrow$ &
Caco-2 $\uparrow$ &
RRCK $\uparrow$ &
MDCK $\uparrow$ \\
\midrule
Random Feasible
& $-7.047 \pm 0.009$
& $-6.702 \pm 0.021$
& $-6.192 \pm 0.018$
& $-6.047 \pm 0.020$ \\

Empirical Ref.
& $-7.102$
& $-6.785$
& $-6.244$
& $-6.103$ \\

Generic-SB
& $-6.986 \pm 0.005$
& $-6.643 \pm 0.005$
& $-6.159 \pm 0.007$
& $-5.996 \pm 0.005$ \\

Direct Plan Ranker
& $-6.903 \pm 0.009$
& $-6.572 \pm 0.021$
& $-6.092 \pm 0.009$
& $-5.942 \pm 0.017$ \\

\textbf{StapleBridge}
& $\mathbf{-6.762 \pm 0.014}$
& $\mathbf{-6.420 \pm 0.004}$
& $\mathbf{-5.948 \pm 0.007}$
& $\mathbf{-5.780 \pm 0.012}$ \\
\bottomrule
\end{tabular}
\end{table}

\subsection{Structural compatibility with the parent lead}
\label{sec:structural_results}

\begin{table}[t]
\centering
\caption{
\textbf{Post-hoc structural compatibility.}
\textbf{A}, parent-peptide backbone preservation after frozen product reconstruction and relaxation; relaxation success is reported over 96 E/Z molecule-isomer jobs per method.
\textbf{B}, receptor-interface preservation on the common $n=31$ subset.
Brackets denote bootstrap 95\% confidence intervals.
}
\label{tab:main_structure}
\vspace{0.4em}

\footnotesize
\renewcommand{\arraystretch}{0.92}

\begin{tabular*}{0.8\linewidth}{@{\extracolsep{\fill}}lcc@{}}
\toprule
\multicolumn{3}{l}{\textit{A. Parent-peptide backbone preservation}}\\[-2pt]
Method & C$\alpha$-RMSD mean/med. (\AA) $\downarrow$ & Relax. success $\uparrow$\\
\midrule
Random Feasible       & 1.394 / 1.412 & 84/96 (87.5\%)\\
Empirical Ref.        & 1.373 / 1.230 & 84/96 (87.5\%)\\
Generic-SB            & 1.370 / 1.130 & 84/96 (87.5\%)\\
DPR                   & 1.300 / 1.150 & 85/96 (88.5\%)\\
\textbf{StapleBridge} & \textbf{1.106 / 0.660} & \textbf{86/96 (89.6\%)}\\
\midrule
\multicolumn{3}{l}{\textit{B. Receptor-interface preservation ($n=31$)}}\\[-2pt]
Method & Contact retention $\uparrow$ & iRMSD (\AA) $\downarrow$\\
\midrule
Random Feasible       & 0.686 [0.656, 0.710] & 1.416 [1.237, 1.629]\\
Empirical Ref.        & 0.682 [0.661, 0.701] & 1.386 [1.227, 1.550]\\
Generic-SB            & 0.701 [0.683, 0.739] & 1.215 [1.084, 1.369]\\
DPR                   & 0.730 [0.704, 0.753] & 1.280 [1.153, 1.414]\\
\textbf{StapleBridge} & \textbf{0.795 [0.776, 0.823]} & \textbf{0.883 [0.741, 1.050]}\\
\bottomrule
\end{tabular*}
\end{table}

We next evaluated whether the selected interventions remain compatible with the three-dimensional structure and receptor-bound context of the parent peptides. This is important because the starting peptide already encodes functional structural interactions that stapling should preserve as much as possible. For backbone evaluation, the frozen selected products were reconstructed from the deposited peptide structures and relaxed using the validation-frozen GFN-FF/ALPB-water protocol. Of the 53 supported peptides, 48 contain the complete N/CA/C/O backbone required for reconstruction. Both E and Z staple isomers were evaluated, yielding 96 molecule-isomer jobs per method. Receptor-interface preservation was evaluated separately on the common 31-peptide subset with complete measurements across all methods. This aggregate analysis uses the frozen reconstructed products in the deposited receptor coordinate frame, without the additional receptor-aware local refinement used in the case studies below. Backbone preservation is measured by C$\alpha$-RMSD, while receptor-interface preservation is quantified by native-contact retention ($F_{\mathrm{nat}}$) and interface RMSD (iRMSD). Complete metric and reconstruction definitions are given in Appendices~\ref{app:metrics} and~\ref{app:structural_validation}.

StapleBridge showed the lowest mean/median backbone deviation, with a C\(\alpha\)-RMSD of 1.106/0.660 Å, and the highest observed relaxation completion rate of 89.6\%, compared with 88.5\% for DPR and 87.5\% for the other baselines (Table~\ref{tab:main_structure}A). All reconstructed molecules retained their frozen product identity, and every successful relaxation completed under ALPB water without gas-phase fallback. Under the frozen structural protocol, StapleBridge-selected products preserved the deposited parent backbone more closely than the evaluated baselines while maintaining a high relaxation completion rate. Appendix~\ref{sec:appendix_case_studies} provides representative molecule-level examples showing how differences in anchor placement and staple chemistry translate into distinct relaxed peptide geometries.

We next examine whether this structural compatibility extends to the receptor-bound context. On the common $n=31$ subset, StapleBridge achieved the highest native-contact retention ($F_{\mathrm{nat}}=0.795$) and the lowest iRMSD ($0.883$~\AA), compared with $0.730$ and $1.280$~\AA\ for DPR. Under the common receptor-frame evaluation, StapleBridge preserved more native receptor contacts and produced less interface displacement than the matched baselines.
Together with the backbone analysis, these results support structural preservation across both parent-peptide and receptor-interface views.

\subsection{Molecular case studies under receptor-aware refinement}

We further examined whether selected interventions remain compatible with the
receptor-bound geometry after an additional receptor-aware local refinement.
These case studies included the receptor during local Vina refinement
and provide molecule-level illustrations (Figure~\ref{fig:6seo_interface}).

For 6seo, StapleBridge retained more native contacts and a lower iRMSD than the
three baselines after refinement
($F_{\mathrm{nat}}=0.677$, iRMSD$=1.057$~\AA), while increasing predicted
permeability by $+0.365$. For 5onp, the selected intervention also remained close
to the deposited receptor-bound geometry
($F_{\mathrm{nat}}=0.908$, iRMSD$=1.000$~\AA).
Together, these examples illustrate that the selected stapling interventions can remain structurally compatible after an additional receptor-aware refinement step. Additional molecule-level comparisons of selected interventions and relaxed structures appear in Appendix~\ref{app:interface_cases}.

\par\noindent\begin{minipage}{\linewidth}
\makeatletter\def\@captype{figure}\makeatother
\setlength{\abovecaptionskip}{4pt}
\centering
    \includegraphics[width=1\linewidth]{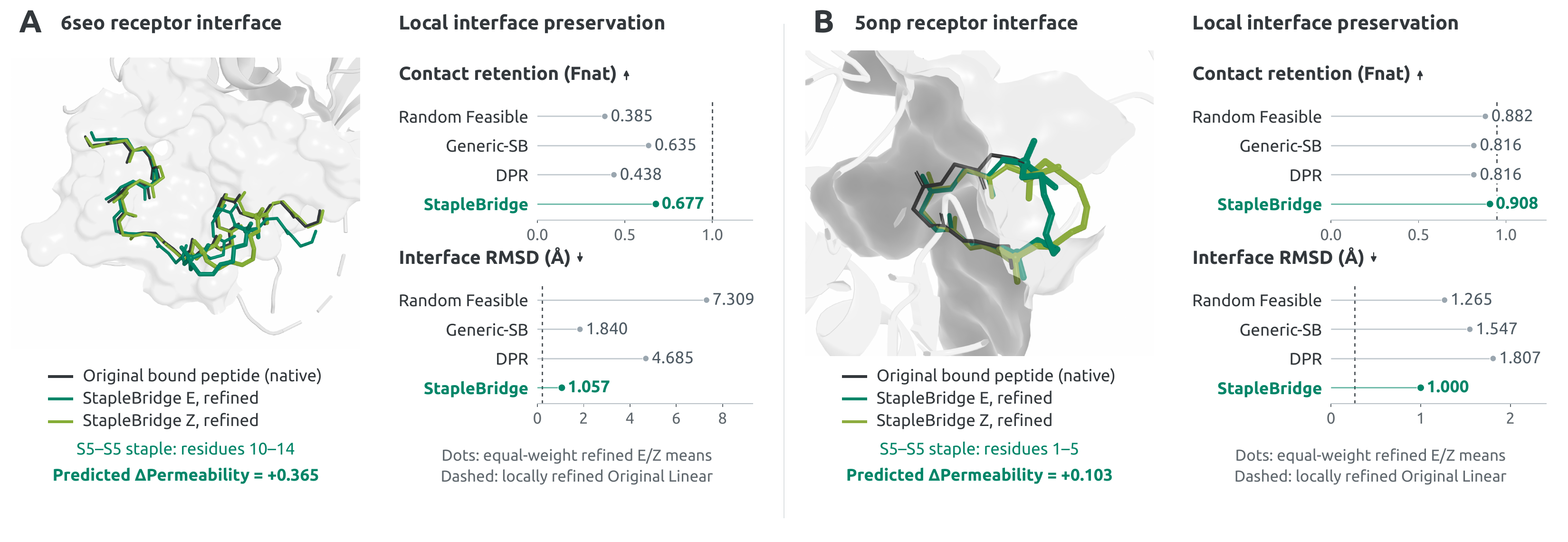}
    \caption{\small
    \textbf{Receptor-aware local-refinement case studies.}
    \textbf{A}, 6seo; \textbf{B}, 5onp.
    For each case, refined StapleBridge E/Z products are overlaid with the deposited receptor-bound peptide, alongside native-contact retention ($F_{\mathrm{nat}}$) and iRMSD after local Vina refinement for all methods.
    Points denote equal-weight refined E/Z means; the dashed vertical reference line in each metric panel indicates the locally refined Original Linear value.
}
    \label{fig:6seo_interface}
\end{minipage}

\subsection{Portability beyond hydrocarbon stapling}

Finally, we tested whether the structured intervention-control formulation can be instantiated for peptide chemistries beyond hydrocarbon stapling. The two settings are N-methylation, a local backbone chemical edit that does not alter peptide topology, and disulfide cyclization, a topology-changing covalent constraint. For each chemistry, we retained the same plan-based control formulation while replacing only the chemistry-specific intervention catalog and hard-feasibility rules. On the fixed 72-peptide evaluation sets, products selected with StapleBridge had the best predicted permeability improvement and the lowest Plan Regret for both chemistries (Table~\ref{tab:cross_chemistry}). 
These experiments used chemistry-specific models and intervention spaces to assess the portability of the control formulation. The results support extending plan-level control to chemically distinct peptide-editing problems.

\begin{table*}[t]
\centering
\caption{
\textbf{Portability beyond hydrocarbon stapling.}
Results on disulfide cyclization and N-methylation using chemistry-specific intervention spaces.
Values are mean $\pm$ standard deviation over three seeds. No Empirical Ref. baseline is reported for disulfide cyclization because no chemistry-specific empirical mode prior is defined.
}
\label{tab:cross_chemistry}

\small
\setlength{\tabcolsep}{5.5pt}
\renewcommand{\arraystretch}{1.12}

\begin{tabular}{@{}lccc@{}}
\toprule
Method &
\shortstack{Permeability Improved (\%) $\uparrow$} &
\shortstack{$\Delta$Permeability $\uparrow$} &
\shortstack{Plan Regret $\downarrow$} \\
\midrule

\multicolumn{4}{@{}l}{\textit{\textbf{Disulfide cyclization}}} \\[1.2pt]

Rand. Feasible
& $56.02 \pm 1.60$
& $0.039 \pm 0.003$
& $0.942 \pm 0.012$ \\

Generic-SB
& $71.76 \pm 1.60$
& $0.110 \pm 0.028$
& $0.578 \pm 0.142$ \\

DPR
& $73.61 \pm 1.39$
& $0.143 \pm 0.004$
& $0.392 \pm 0.025$ \\

\textbf{StapleBridge}
& $\mathbf{80.56 \pm 0.00}$
& $\mathbf{0.171 \pm 0.004}$
& $\mathbf{0.274 \pm 0.023}$ \\

\midrule

\multicolumn{4}{@{}l}{\textit{\textbf{N-methylation}}} \\[1.2pt]

Rand. Feasible
& $59.72 \pm 2.41$
& $0.016 \pm 0.007$
& $0.340 \pm 0.037$ \\

Empirical Ref.
& $61.11$
& $0.018$
& $0.330$ \\

Generic-SB
& $58.33 \pm 7.22$
& $0.019 \pm 0.006$
& $0.326 \pm 0.028$ \\

DPR
& $61.11 \pm 1.39$
& $0.019 \pm 0.003$
& $0.336 \pm 0.014$ \\

\textbf{StapleBridge}
& $\mathbf{65.28 \pm 2.78}$
& $\mathbf{0.026 \pm 0.003}$
& $\mathbf{0.306 \pm 0.013}$ \\

\bottomrule
\end{tabular}
\end{table*}

\section{Discussion and Conclusion}

In this work, we introduced StapleBridge for optimizing existing peptide leads through chemically feasible local modifications. Grounded in KL-regularized stochastic control and soft-terminal Schr\"odinger formulations \citep{todorov2006linearly,chen2021optimal,garg2024soft}, StapleBridge exploits the finite, lead-specific intervention space and canonical plan--product mapping to obtain an exactly computable intervention distribution under the specified reference and terminal objective. Distilling this exact target into an amortized controller enables intervention selection on unseen leads without exhaustive terminal-property reranking. Improved intervention selection, together with cross-predictor permeability evaluation and frozen structural analyses, supports the use of the formulation for constrained peptide refinement.

Experimental stapling studies have established that staple placement and chemistry influence cellular activity and target interactions \citep{chandramohan2024design,reyes2025structure}. Our results provide a computational basis for prioritizing these modifications, with permeability improvements consistently supported by PeptiVerse and the separately trained CPMP predictors\citep{zhang2026peptiverse,jiang2025cyclic}. Prospective paired measurements of parent and modified peptides will be required to determine whether these computational gains translate into improved measured permeability with retained target binding. Coverage also depends on the intervention catalog, which supported 53 of the 77 test leads. The N-methylation and disulfide-cyclization results support extending the same control formulation through chemistry-specific catalogs and feasibility rules. Overall, StapleBridge enables property-guided refinement of existing peptide leads by learning feasible chemical interventions from exact control targets without paired parent--product supervision.

\subsection*{AI use statement}
We used generative AI tools to refine the writing and assist with manuscript review. The authors take responsibility for the final manuscript.

\subsection*{Reproducibility statement}
Section~\ref{sec:method} defines the feasible interventions, exact control target, and training objectives. Appendices~\ref{app:data}--\ref{app:metrics} document data preprocessing, splits, implementation settings, baselines, and evaluation metrics. Appendix~\ref{app:structural_validation} describes the frozen structural protocol, and Appendix~\ref{app:reproducibility} specifies repeated-run aggregation and checkpoint selection. Code is available at \url{https://anonymous.4open.science/r/Staplebridge-A05A/}.

\subsection*{Ethics statement}

This work is entirely computational and does not involve human participants, identifiable personal data, animal experiments, or prospective biological experiments. All evaluations are performed using previously available peptide--protein structural benchmarks and computational property predictors. StapleBridge is intended to support peptide lead optimization by prioritizing chemically feasible interventions for downstream validation; the predicted permeability and structural outcomes reported in this work should therefore not be interpreted as experimentally established therapeutic efficacy or safety. As with other computational molecular-design methods, any candidates proposed by the framework require appropriate experimental validation and domain-specific safety assessment before practical use.

\bibliography{references}
\bibliographystyle{iclr2027_conference}

\appendix
\section*{Appendix}

\section{Dataset construction and preprocessing}
\label{app:data}

\paragraph{Data provenance.}
The primary development dataset, \textbf{PepBench}, is constructed from all dimers extracted from the Protein Data Bank (PDB). We filter for complexes with receptors longer than 30 residues and ligands between 4 and 25 residues. To ensure non-redundancy, we remove duplicated complexes where both the receptor and peptide share over 90\% sequence identity, resulting in 6,105 non-redundant complexes.

For held-out testing, we use the \textbf{LNR benchmark}, comprising 93 expert-curated protein--peptide complexes \citep{tsaban2022harnessing}. To minimize target leakage, receptor sequences are clustered at
40\% sequence identity, and development examples sharing a cluster
with an LNR receptor are removed. This leakage-control step removes
1,834 of the 6,105 non-redundant complexes, leaving 4,271 development
complexes, which are split into 4,157 training and 114 validation
complexes. The resulting PepBench split contains 4,157 training and 114 validation complexes, while LNR is reserved exclusively for testing.

\paragraph{PDB-to-lead preprocessing.}
We apply a fixed preprocessing pipeline to all splits. For each complex, we extract the specified receptor and peptide chains from the corresponding PDB structure, convert residues to their one-letter sequence representation, and retain one C$\alpha$ coordinate per residue. Examples are discarded if either the receptor or peptide chain cannot be parsed into a valid sequence or if the peptide falls outside the preprocessing length range of 5-25 residues. This produces 4,020 training leads, 111 validation leads, and 78 LNR test leads from the original 4,157/114/93 entries. Among the 78 processed LNR examples, one peptide exceeds this limit, yielding the final 77-lead test benchmark used in all reported experiments. Table~\ref{tab:data-processing} summarizes the resulting splits.

\begin{table}[h]
\centering
\caption{
\textbf{Dataset construction.}
The train and validation sets are derived from the PDB-based benchmark splits,
whereas the held-out test set is taken from LNR. The final hydrocarbon test
benchmark additionally restricts peptide length to at most 25 residues.
}
\label{tab:data-processing}
\small
\begin{tabular}{lccc}
\toprule
Split & Upstream entries & After PDB preprocessing & Final benchmark \\
\midrule
Train & 4,157 & 4,020 & 4,020 \\
Validation & 114 & 111 & 111 \\
LNR Test & 93 & 78 & 77 \\
\bottomrule
\end{tabular}
\end{table}

\paragraph{No outcome-dependent filtering.}
The preprocessing procedure is independent of StapleBridge predictions and optimization outcomes.  We do not filter or reweight examples according to PeptiVerse properties, hard-support status, generated candidates, or model success.  The processed train and validation files are direct outputs of the PDB-to-lead extraction pipeline, with no additional normalization, data augmentation, or feature-engineering stage.  Thus, the reduction from the upstream splits reflects only fixed structural parsing and sequence-length criteria.

\paragraph{Structural information.}
For every retained example, the preprocessing pipeline stores both the peptide and receptor sequences together with their C$\alpha$ coordinates from the input PDB complex. These coordinates are used for predefined geometry-aware feasibility checks and plan-specific geometric descriptors; they do not provide paired stapled-product supervision. The benchmark itself contains linear peptide leads and does not provide experimentally paired hydrocarbon-stapled products.

\paragraph{Hard-support coverage.}
Hard support is determined independently of the property predictors using the criterion in~\eqref{eq:hard-support}. Of the 77 held-out LNR leads, 53 admit at least one valid hydrocarbon-stapling plan and 24 do not. We fix this 53-lead set before property evaluation and use it consistently for all support-conditioned comparisons. We retained unsupported leads when reporting test-set coverage.

\begin{figure}[t]
    \centering
    \includegraphics[width=\linewidth]{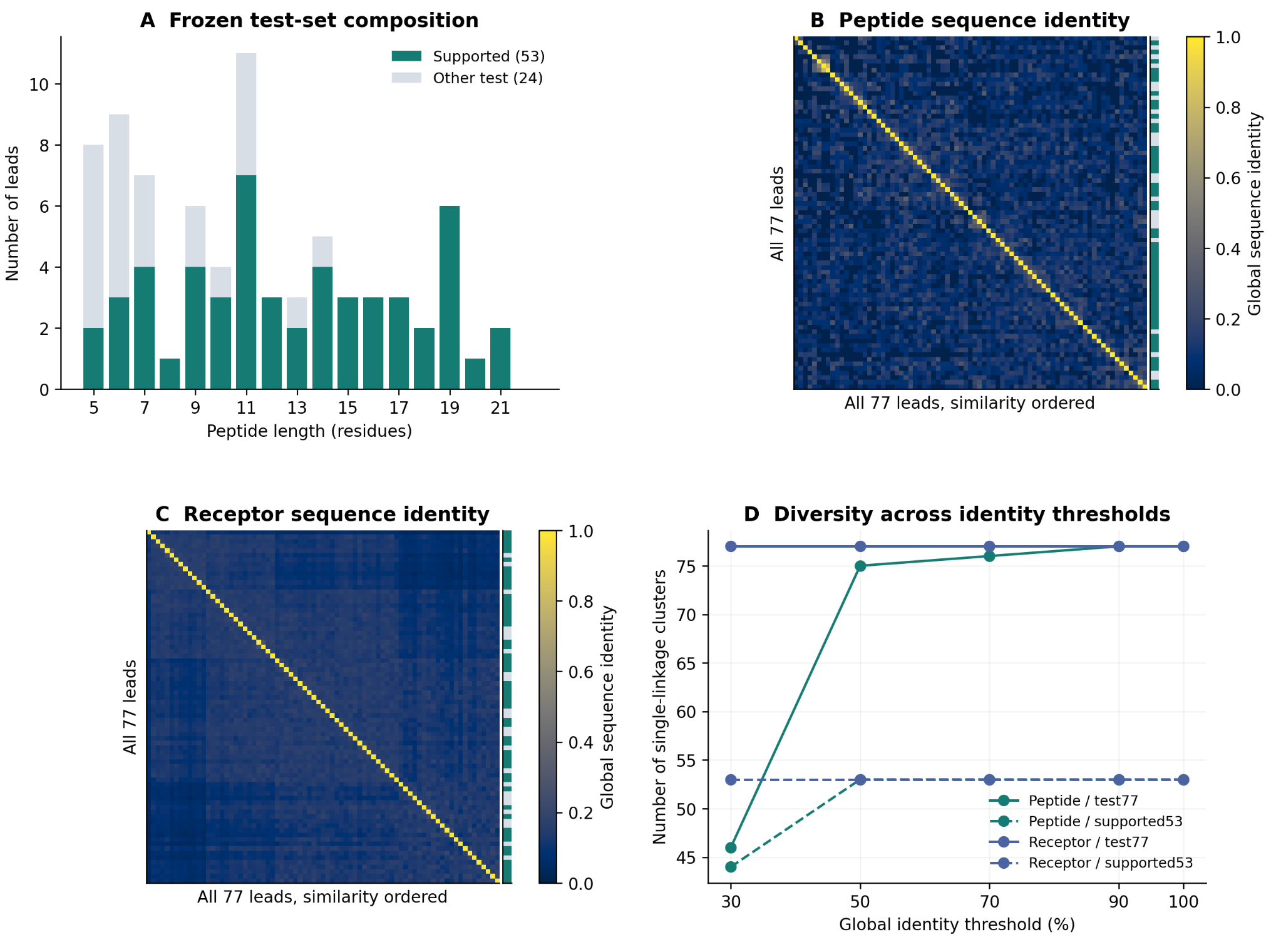}
    \caption{
    \textbf{Sequence and receptor diversity of the held-out benchmark.}
    \textbf{A}, Peptide-length distribution of the 77 test leads, distinguishing the 53 hard-supported peptides from the remaining 24 leads.
    \textbf{B}, Pairwise global sequence-identity matrix for all 77 test peptides.
    \textbf{C}, Pairwise global sequence-identity matrix for their corresponding receptors.
    \textbf{D}, Number of single-linkage sequence clusters across identity thresholds for the full test set and the hard-supported subset.
    Pairwise identities are computed using global BLOSUM62 alignments, with gap columns included in the identity denominator. Heatmaps are ordered by sequence similarity, and green side strips indicate hard-supported leads. Sequence clusters characterize test-set diversity and do not represent data-split assignments.
    }
    \label{fig:dataset_diversity}
\end{figure}

\paragraph{Test-set diversity analysis.}
To further characterize the held-out benchmark, we examined peptide-length distributions, pairwise sequence identity, and receptor diversity across the fixed test set (Figure~\ref{fig:dataset_diversity}). The 77 test leads contain 77 unique peptide sequences spanning 5--21 residues (median length: 11), of which 53 satisfy the predefined hard-support constraints. As shown in Figure~\ref{fig:dataset_diversity}A, the supported peptides span the full observed length range rather than being restricted to a narrow subset.

We further assessed sequence redundancy using pairwise global alignments with BLOSUM62 and single-linkage clustering at different identity thresholds. At 30\% sequence identity, the full test set forms 46 peptide clusters, while the 53 hard-supported peptides form 44 clusters. At 50\% identity, these numbers increase to 75 and 53, respectively (Figure~\ref{fig:dataset_diversity}B,D). Receptor sequences exhibit even greater diversity under the same alignment protocol: all 77 test receptors form separate clusters at 30\% global sequence identity, with the 53 supported leads corresponding to 53 distinct receptor clusters (Figure~\ref{fig:dataset_diversity}C,D).

These analyses indicate that the hard-supported benchmark retains substantial peptide-sequence and receptor diversity. The sequence-identity clustering provides a descriptive characterization of the frozen test set and is distinct from the receptor-homology-aware splitting procedure used to prevent development--test overlap.

\section{Implementation Details}
\label{app:implementation}
The primary configuration uses 4,020 training leads, 111 validation leads, 10 epochs, horizon 8, at most 128 neighboring actions, chunk size 32, and four committed plans per lead for execution-policy training. Main results for StapleBridge and stochastic/learned baselines are reported over three independent runs using predefined random seeds. The repeated runs use seeds 42, 101, and 202. Seed 42 is used as the predefined representative run for post-hoc structural analysis and case visualization. The control coefficient is $\beta=1$ and the plan-loss weight is 1. The plan scorer uses hidden dimension 128. The ESM2-650M reference is frozen and evaluated offline with a persistent cache. PeptiVerse is used in strict SMILES mode with fallback disabled and predictions cached. The hydrocarbon property scorer constructs neutral canonical E/Z product SMILES and averages their permeability-penetrance predictions.

The reported catalog enables S5-S5/$i,i{+}4$ and R8-S5/$i,i{+}7$. 
The C$\alpha$ windows stored with the enabled blocks are 4.5-7.5~\AA{} and 8.5-13.0~\AA{}. The hard-support predicate uses geometry tolerance 2.5, edit budget 6, minimum sequence identity 0.6, and disallows protected-position edits. The same property-free predicate is applied in training, validation, and test evaluation. The terminal-energy coefficients are \(\lambda_{\mathrm{prop}}=5.0\), \(\lambda_{\mathrm{edit}}=0.2\), \(\lambda_{\mathrm{geom}}=1.0\), and \(\lambda_{\mathrm{block}}=0.2\), with \(\beta=1\).

\paragraph{Execution-policy objective.}
For the sampled batch $\mathcal B_x$ of canonical-completing reference
trajectories for lead $x$, normalized terminal-energy weights are
\begin{equation}
    w_x(\tau)
    =
    \frac{
        \exp[-\beta E_T(Z_T;x)]
    }{
        \sum_{\tau'\in\mathcal B_x}
        \exp[-\beta E_T(Z'_T;x)]
    }.
\end{equation}
The weighted likelihood objective is
\begin{equation}
\label{eq:exec-loss}
    \mathcal L_{\mathrm{exec}}
    =
    -
    \sum_{\tau}
    w_x(\tau)
    \sum_t
    \log
    P_\phi
    (
        z_{t+1}\mid z_t,x,p,t
    ),
\end{equation}
with non-completing and non-canonical trajectories receiving no positive
weight. The full learning objective is
\begin{equation}
\label{eq:total-loss}
    \mathcal L
    =
    \mathcal L_{\mathrm{exec}}
    +
    \lambda_{\mathrm{plan}}
    \mathcal L_{\mathrm{plan}}.
\end{equation}

\section{Baseline Definitions}
\label{app:baselines}

All baselines operate on the same hydrocarbon-stapling task, use the same
property-independent hard-feasible intervention support, and are evaluated with
the same frozen PeptiVerse and structural protocols as StapleBridge. They differ
in how an intervention is selected.

\paragraph{Random Feasible.}
For each supported lead, an intervention is sampled uniformly from the common
strict feasible set $\mathcal H(x)$. This baseline controls for gains that can
arise solely from restricting generation to chemically and geometrically valid
hydrocarbon staples, without empirical staple preferences or learned
lead-specific control. Results are averaged over three predefined independent
random seeds.

\paragraph{Empirical Reference.}
Under Empirical Reference, interventions are drawn directly from the
intervention-level reference distribution $q_{\mathrm{ref}}(p\mid x)$ without
learned terminal control. This comparison tests whether population-level staple
preferences encoded by the reference process are sufficient for lead optimization.
Under the frozen evaluation protocol this baseline is deterministic and is
therefore evaluated once.

\paragraph{Generic-SB.}
Generic-SB is the primary matched learned baseline. It shares the peptide leads,
hydrocarbon chemistry, hard-feasibility constraints, surrogate property objective,
and evaluation pipeline with StapleBridge, while replacing the explicit
plan-level representation and exact intervention target $q^\star(p\mid x)$ with a
flat action-space bridge. This comparison isolates the contribution of structured
plan-level supervision from generic bridge-based optimization. Results are reported
as mean $\pm$ standard deviation over the same three predefined seeds used for
StapleBridge.

\paragraph{Direct Plan Ranker.}
Direct Plan Ranker (DPR) is a matched plan-level learned baseline designed
to separate the benefit of explicit plan representation from exact plan-level
supervision. For each lead, the same property-independent feasible intervention
set $\mathcal{H}(x)$, lead representation, plan descriptors, and geometry
features are used as in the StapleBridge controller. Training fits a scalar score from the terminal
objective and ranks feasible plans by that score. Inference returns the
highest-ranked feasible intervention without access to $q^\star$ or test-time
property reranking. This baseline therefore controls for explicit plan-level
modeling and tests the additional value of exact plan-level supervision.
Results are reported as mean $\pm$ standard deviation over the same three
predefined seeds used for StapleBridge.

\paragraph{Original Linear.}
The unmodified linear peptide is the parent reference for computing lead-relative property changes such as $\Delta$Permeability.

\section{Evaluation Metrics}
\label{app:metrics}

Evaluation covers three complementary perspectives, namely property improvement
relative to the input lead, intervention-selection quality, and post-hoc
structural compatibility. Unless otherwise stated, all
support-conditioned metrics are computed on the fixed 53-lead hard-supported
subset of the 77-lead test set.

\paragraph{Predicted property improvement.}
For each lead $x$, let $\hat p$ denote the intervention selected by a method and
$\bar z(x,\hat p)$ its corresponding canonical stapled product. Let
$f_{\mathrm{perm}}(\cdot)$ denote the
PeptiVerse-predicted permeability. For stapled
products, predictions are averaged over the corresponding E/Z hydrocarbon
products using the same frozen evaluation protocol for all methods.

We define the lead-relative permeability change as
\begin{equation}
\Delta \mathrm{Perm}(x)
=
f_{\mathrm{perm}}(\bar z(x,\hat p))
-
f_{\mathrm{perm}}(x).
\end{equation}
The reported $\Delta$Permeability is the mean of these
lead-relative changes over the fixed hard-supported test set.

\textbf{Permeability Improved} measures the fraction of supported leads for
which the selected stapled product has higher predicted permeability than its
linear parent,
\begin{equation}
\mathrm{PermImproved}
=
\frac{1}{|\mathcal S|}
\sum_{x\in\mathcal S}
\mathbb{I}
\left[
\Delta \mathrm{Perm}(x)>0
\right],
\end{equation}
where $\mathcal S$ denotes the fixed 53-lead hard-supported subset.
These quantities report surrogate-model predictions.

\paragraph{Plan Regret.}
We additionally evaluate each selected intervention using a fixed common
criterion that combines terminal product utility with the predefined
intervention reference. For each peptide, Plan Regret is the difference
between the score of the selected intervention and the best score attainable
within the same feasible intervention set. We report the mean across
supported leads, with lower values indicating closer alignment with this
common intervention objective.

\paragraph{Recovery of the exact intervention distribution.}
For analyses of the amortized controller, we additionally compare
$q_\theta(p\mid x)$ with the exact intervention distribution
$q^\star(p\mid x)$. \textbf{Top-1 Agreement} is the fraction of supported
leads for which the highest-probability intervention under $q_\theta$ matches
that under $q^\star$,
\begin{equation}
\mathrm{Top1}
=
\frac{1}{|\mathcal S|}
\sum_{x\in\mathcal S}
\mathbb{I}
\left[
\arg\max_p q_\theta(p\mid x)
=
\arg\max_p q^\star(p\mid x)
\right].
\end{equation}
\textbf{Spearman correlation} measures agreement between the complete rankings
of feasible interventions induced by $q_\theta$ and $q^\star$ for each lead,
and is averaged across supported leads. Top-1 Agreement therefore measures
recovery of the best intervention, whereas Spearman correlation captures
agreement over the broader feasible-plan ordering.

\paragraph{Structural compatibility.}
Structural validation is performed after intervention selection and does not
affect training, checkpoint selection, or test-time plan ranking. Each frozen
hydrocarbon-stapled product is explicitly reconstructed and relaxed using the
predefined 3D protocol. We use lead-backbone C$\alpha$-RMSD as the primary
Structural compatibility metric,
\begin{equation}
\mathrm{CA\mbox{-}RMSD}
=
\sqrt{
\frac{1}{N_{\mathrm{CA}}}
\sum_{i=1}^{N_{\mathrm{CA}}}
\left\|
\mathbf r_i^{\,\mathrm{stapled}}
-
\mathbf r_i^{\,\mathrm{lead}}
\right\|_2^2
},
\end{equation}
where $N_{\mathrm{CA}}$ is the number of aligned C$\alpha$ atoms and
$\mathbf r_i^{\,\mathrm{stapled}}$ and $\mathbf r_i^{\,\mathrm{lead}}$ are their
coordinates after backbone alignment. Lower values indicate that the relaxed stapled
product remains closer to the deposited backbone geometry of the input lead.

We additionally report the change in helicity relative to the corresponding
linear lead and the fraction of reconstructed molecule-isomers that
successfully complete the frozen relaxation protocol. Relaxation success is a
3D processing and geometry-sanity measure.

\paragraph{Receptor-interface preservation.}
We evaluate whether the selected stapling intervention preserves the receptor-bound geometry of the parent peptide using two complementary metrics.  Native-contact retention ($F_{\mathrm{nat}}$) is the fraction of receptor--peptide contacts present in the deposited complex that remain present after reconstruction of the frozen stapled product in the deposited receptor coordinate frame.  Interface RMSD (iRMSD) measures the RMSD of the peptide--receptor interface relative to the deposited complex after receptor alignment.  Higher $F_{\mathrm{nat}}$ indicates greater preservation of native intermolecular contacts, whereas lower iRMSD indicates smaller displacement of the binding interface.  This aggregate evaluation does not include the additional receptor-aware local refinement used in the molecular case studies.  For hydrocarbon staples, E and Z stereoisomers are evaluated independently and combined with equal weight.

\paragraph{Repeated-run aggregation.}
Random Feasible, Generic-SB, Direct Plan Ranker, and StapleBridge are evaluated over the same three
predefined independent seeds where applicable. For each run, metrics are first
computed over the fixed supported lead set, after which we report the mean and
standard deviation across runs. Empirical Reference is deterministic under the
frozen evaluation protocol and is therefore evaluated once.

\section{Orthogonal 3D Validation of Frozen StapleBridge Designs}
\label{app:structural_validation}
Although StapleBridge is trained entirely in the discrete intervention space, each predicted stapling plan corresponds to a concrete hydrocarbon-stapled molecule. We therefore performed a post-hoc 3D analysis to examine whether the frozen designs remain structurally compatible with the input linear leads.
All relaxation-derived structures, descriptors, and scores were computed after training, checkpoint selection, and intervention selection. The analysis evaluates the frozen selected products.

\paragraph{Frozen structural protocol.}
For each structurally eligible hard-supported test lead, we started from the deposited linear-peptide structure and reconstructed the frozen S5/R8 hydrocarbon-stapled product. Of the 53 hard-supported test leads, 48 contained the complete deposited N/CA/C/O backbone required by the frozen structural protocol. The remaining five were fixed input-level abstentions. Newly introduced side-chain and linker coordinates were initialized locally while retaining the input peptide backbone. Structures were subsequently relaxed using the protocol selected exclusively on the validation split. The protocol used GFN-FF with ALPB water, tight optimization, and restrained peptide-backbone atoms. The $E$ and $Z$ staple isomers were reconstructed and analyzed independently and aggregated with equal weight. The same frozen protocol was applied to Random Feasible, Empirical Reference Only, Generic-SB, Direct Plan Ranker, and StapleBridge. No test-dependent structural reranking, product reselection, global refolding, or post-hoc protocol adjustment was performed.

\paragraph{Lead-structure preservation.}
To assess preservation of the input lead, we use the C$\alpha$ RMSD between the relaxed stapled product and the deposited linear-lead structure as the primary structural readout. Lower values indicate that the stapling intervention perturbs the original lead backbone less strongly.
Products selected with StapleBridge had the lowest mean and median backbone deviation under the frozen structural protocol among all evaluated stapling strategies (Table~\ref{tab:structural_validation}). Their mean/median C$\alpha$-RMSD is 1.106/0.660~\AA, compared with 1.300/1.150~\AA\ for Direct Plan Ranker (DPR) and 1.370/1.130~\AA\ for Generic-SB. The mean C$\alpha$-RMSD under Random Feasible and Empirical Reference are 1.394 and 1.373~\AA, respectively. This trend is notable because backbone preservation is not included in the optimization objective.

Products selected with StapleBridge also showed the largest mean increase in helical character after relaxation. All evaluated stapling strategies exhibited positive mean $\Delta$Helicity relative to their corresponding deposited leads, with StapleBridge achieving a $\Delta$Helicity of $+0.112$, compared with $+0.067$ for Direct Plan Ranker, $+0.041$ for Empirical Reference, $+0.028$ for Random Feasible, and $+0.019$ for Generic-SB. Together with the lower backbone deviation, these results indicate that the interventions selected by StapleBridge remain compatible with the parent-peptide conformation while showing a stronger tendency to preserve or increase helical character under the frozen relaxation protocol.

\begin{table}[t]
    \centering
    \small
    \caption{
    \textbf{Post-hoc structural compatibility of frozen products.}
    Lead C$\alpha$-RMSD measures deviation from the deposited linear-lead structure.
    $\Delta$Helicity is computed relative to the corresponding deposited lead.
    Relaxation success denotes molecule-isomers that successfully completed
    the frozen ALPB-water relaxation protocol with numerical convergence. It measures structural-processing success.
    }
    \label{tab:structural_validation}
    \begin{tabular}{lccc}
        \toprule
        Method &
        C$\alpha$-RMSD mean / median $\downarrow$ &
        $\Delta$Helicity $\uparrow$ &
        Relaxation success $\uparrow$ \\
        \midrule
        Random Feasible
        & 1.394 / 1.412
        & 0.028
        & 84/96 (87.5\%) \\

        Empirical Ref.
        & 1.373 / 1.230
        & 0.041
        & 84/96 (87.5\%) \\

        Generic-SB
        & 1.370 / 1.130
        & 0.019
        & 84/96 (87.5\%) \\

        Direct Plan Ranker
        & 1.300 / 1.150
        & 0.067
        & 85/96 (88.5\%) \\

        \textbf{StapleBridge}
        & \textbf{1.106 / 0.660}
        & \textbf{0.112}
        & \textbf{86/96 (89.6\%)} \\
        \bottomrule
    \end{tabular}
\end{table}

\paragraph{3D reconstruction and geometry sanity.} 
The explicit 3D reconstruction adds a chemistry-level sanity check on the frozen designs. Across the five stapling strategies, Random Feasible, Empirical
Reference, Generic-SB, Direct Plan Ranker, and StapleBridge, all
480 reconstructed molecule-isomers retained canonical molecular identity
with their frozen product SMILES. Every successfully completed structural optimization was explicitly verified under ALPB-water and reached the requested convergence criterion, with no gas-phase fallback. We observed no systematic violations of macrocycle size or S5/R8 stereochemical configuration. A small number of molecule-isomers did not satisfy the predefined geometry-QC criteria and were included in the reported protocol-level statistics. The products selected with StapleBridge have the highest numerical solvent-aware
relaxation completion rate at 89.6\%, compared with 88.5\% for DPR
and 87.5\% for Random Feasible, Empirical Reference, and Generic-SB.

\paragraph{Summary.} 
Taken together, these results provide an orthogonal structural validation of the permeability-oriented designs. Products selected with StapleBridge combine the strongest functional improvement with the lowest mean and median deviation from the deposited lead backbone, the largest average increase in helical character, and a high rate of successful solvent-aware 3D relaxation. Because these structural quantities were computed after product selection, the results indicate that the learned stapling interventions remain compatible with the structural identity and explicit three-dimensional realization of the input peptide leads.

\section{Case studies of lead-specific staple selection}
\label{sec:appendix_case_studies}

\begin{figure}[t]
    \centering
    \includegraphics[width=1\linewidth]{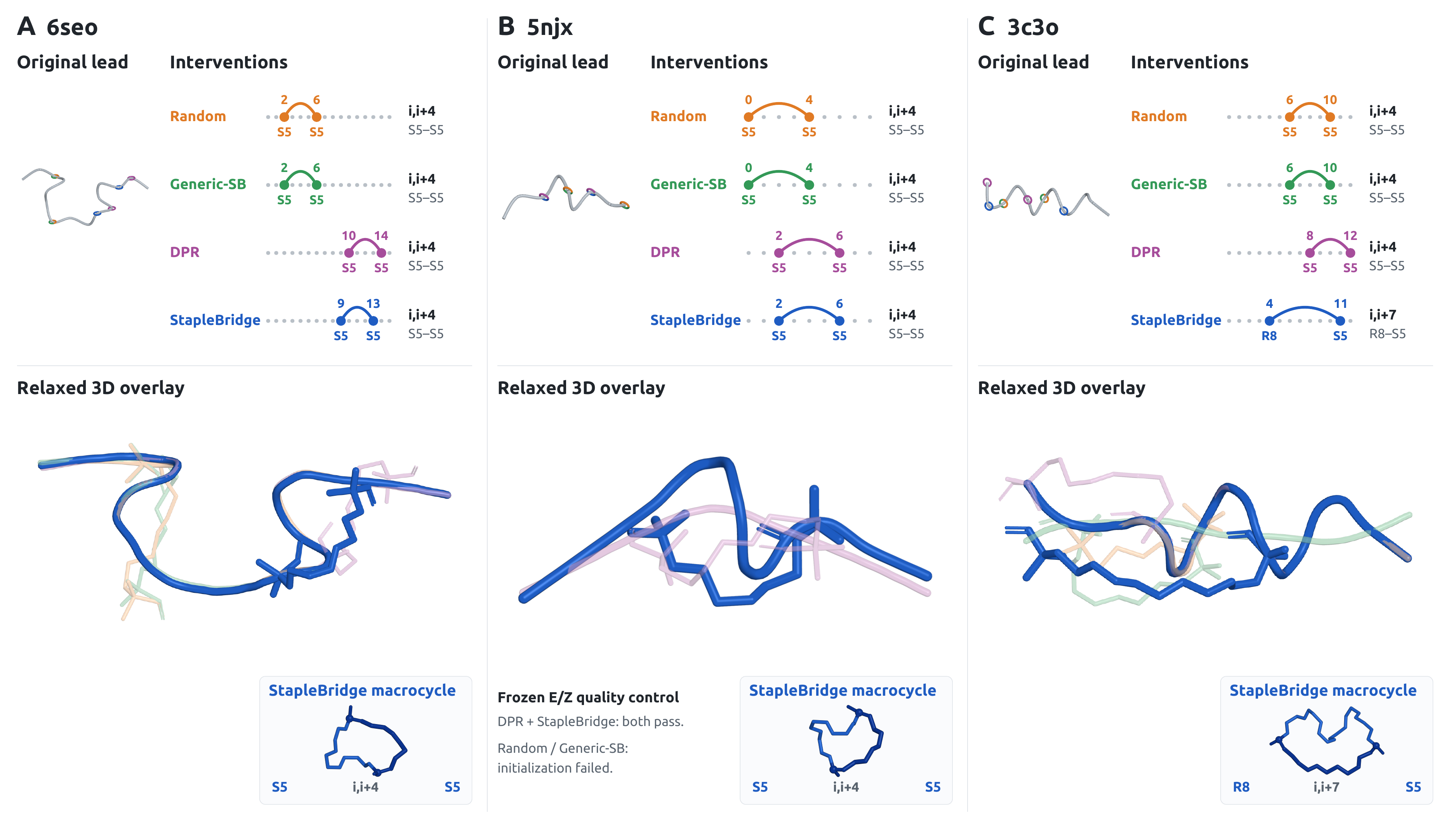}
    \caption{\textbf{Frozen case studies of lead-specific staple interventions.}
    Three test-set examples compare the frozen interventions and solvent-relaxed 3D geometries
    of Random Feasible, Generic-SB, Direct Plan Ranker (DPR), and StapleBridge.
    Insets show the corresponding StapleBridge macrocycles.}
    \label{fig:appendix_case}
\end{figure}

The selected interventions illustrate lead-specific changes in anchor placement and staple chemistry (Figure~\ref{fig:appendix_case}). The three examples cover improved anchor selection under matched chemistry, convergence with a strong plan-level baseline when the preferred intervention is clear, and adaptation of staple chemistry and spacing to the local lead context. All displayed candidates were frozen before visualization, and the relaxed 3D structures were computed for post-hoc analysis. Anchor positions in this appendix are reported using zero-based indexing to match the implementation; residue numbers in the main-text figures use one-based indexing.

For 6seo, all four selections used S5--S5/\(i,i+4\) chemistry but differ in anchor placement. The selected positions were 2:6 under Random Feasible and Generic-SB, 10:14 under DPR, and 9:13 under StapleBridge. Predicted permeability under DPR was 0.730, with \(\Delta\mathrm{Perm.}=+0.275\) and Plan Regret \(0.868\). The corresponding StapleBridge values were 0.820, \(+0.365\), and \(0.417\). Thus, even under matched staple chemistry, exact plan-level supervision yields a more favorable lead-specific intervention.

The 5njx case showed agreement between DPR and StapleBridge. The selected 0:4 S5--S5/\(i,i+4\) plan under Random Feasible and Generic-SB failed E/Z structural initialization, whereas the shared 2:6 intervention under DPR and StapleBridge passed quality control. This shared intervention had permeability 0.639, \(\Delta\mathrm{Perm.}=+0.310\), and zero Plan Regret, illustrating that DPR and StapleBridge can converge to the same intervention when both rank the same feasible plan highest.

The 3c3o case illustrated adaptation in both anchor placement and staple chemistry. The selection under Random Feasible and Generic-SB was S5--S5/\(i,i+4\) at positions 6:10. Under DPR, the same chemistry shifted to positions 8:12, with \(\Delta\mathrm{Perm.}=+0.450\) and Plan Regret \(0.783\). Under StapleBridge, an R8--S5/\(i,i+7\) intervention at 4:11 gave permeability 0.782, \(\Delta\mathrm{Perm.}=+0.583\), and Plan Regret \(0.352\). The example illustrates adaptation of both anchor location and staple mode to the lead context.

These cases complement the aggregate results with molecule-level comparisons of anchor placement, staple chemistry, and structural compatibility.

\section{Expanded receptor-interface refinement cases}
\label{app:interface_cases}

\begin{figure}[t]
    \centering
    \includegraphics[width=\linewidth]{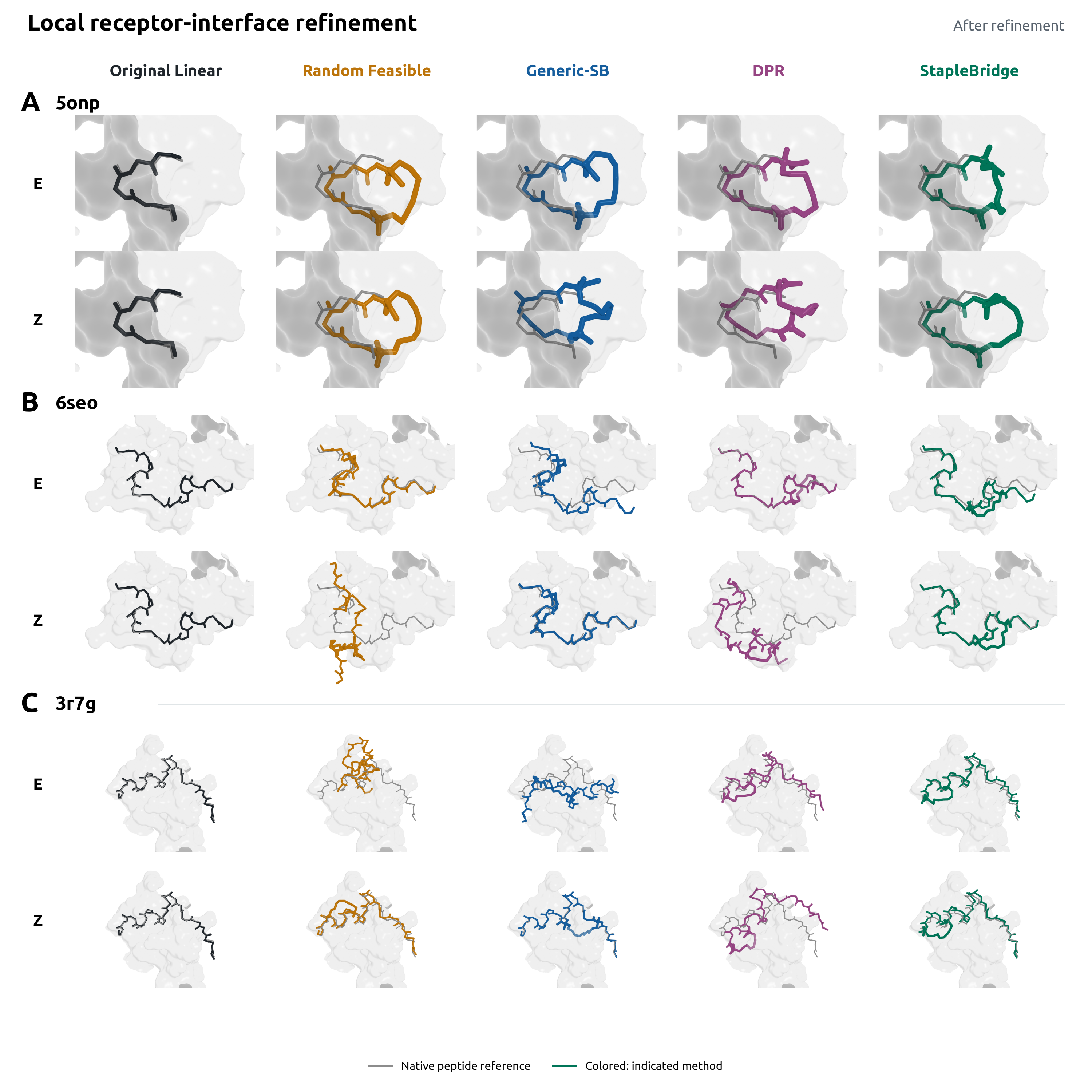}
    \caption{
    \textbf{Expanded receptor-interface refinement examples.}
    Three representative complexes are shown after an additional receptor-aware
    local refinement step: \textbf{A}, 5onp; \textbf{B}, 6seo; and \textbf{C}, 3r7g.
    Columns compare the deposited Original Linear peptide with products selected by
    Random Feasible, Generic-SB, Direct Plan Ranker (DPR), and StapleBridge.
    E and Z hydrocarbon-staple stereoisomers are shown separately.
    The native bound peptide is shown as the reference, while colored structures
    denote the corresponding method-specific refined products.
    }
    \label{fig:appendix_interface_cases}
\end{figure}

Figure~\ref{fig:appendix_interface_cases} provides an expanded molecular view of the receptor-aware local refinement analysis accompanying Figure~\ref{fig:6seo_interface} in the main text. We show three representative complexes (5onp, 6seo, and 3r7g) and compare the frozen interventions selected by Random Feasible, Generic-SB, Direct Plan Ranker (DPR), and StapleBridge. For each hydrocarbon-stapled product, the E and Z stereoisomers are refined separately with the receptor present and visualized against the deposited bound peptide. This analysis is intentionally qualitative and is distinct from the aggregate $n=31$ receptor-interface evaluation reported in Table~\ref{tab:main_structure}. The aggregate analysis evaluates frozen reconstructed products in a common receptor coordinate frame without this additional receptor-aware refinement, whereas the examples here undergo a separate local refinement step. The examples illustrate how intervention choice can lead to different receptor-bound geometries even when all methods start from the same parent complex. In 5onp, the methods produce relatively compact refined conformations around the deposited binding region, while the E/Z stereoisomers retain method-specific local geometries. The 6seo and 3r7g examples exhibit larger differences across interventions, highlighting the sensitivity of the refined receptor-bound configuration to staple placement and chemistry. Across all panels, the StapleBridge products are shown without any post-hoc product reselection; the refinement is applied after the intervention has been fixed.

\section{Reproducibility Statement}
\label{app:reproducibility}
We fixed the splits, hard-support definition, control coefficient, PeptiVerse mode, E/Z aggregation, and checkpoint-selection rule across runs. Random Feasible, Generic-SB, DPR, and StapleBridge were evaluated over three predefined seeds, with results reported as mean $\pm$ standard deviation. Empirical Reference was deterministic and evaluated once. Each learned run used its predefined validation criterion for checkpoint selection. StapleBridge used validation $\mathrm{KL}(q^\star\|q_\theta)$. Test metrics were excluded from model selection.

\end{document}